\documentclass[superscriptaddress,twocolumn,amsmath,amssymb,aps,pra]{revtex4-1}

\usepackage{graphicx}
\usepackage{dcolumn}
\usepackage{bm}
\usepackage{xcolor}
\usepackage{hyperref}
\usepackage{amsmath}
\usepackage{bbold}
\usepackage[T1]{fontenc}

\newcommand{\beq}{\begin{equation}}
\newcommand{\eeq}{\end{equation}}
\newcommand{\beqs}{\begin{equation*}}
\newcommand{\eeqs}{\end{equation*}}
\newcommand{\beqa}{\begin{eqnarray}}
\newcommand{\eeqa}{\end{eqnarray}}
\newcommand{\beqas}{\begin{eqnarray*}}
\newcommand{\eeqas}{\end{eqnarray*}}
\def\bals#1\eals{\begin{align*}#1\end{align*}}
\def\bal#1\eal{\begin{align}#1\end{align}}

\newcommand{\bcent}{\begin{center}}
\newcommand{\ecent}{\end{center}}

\newcommand{\bitem}{\begin{itemize}}
\newcommand{\eitem}{\end{itemize}}

\begin{document}

\title{Projectile-trajectory dependence of electronic-energy-loss 
fluctuations in solids}

\author{Hongrui Zhang}
\affiliation{Theory of Condensed Matter, Cavendish Laboratory, 
University of Cambridge, J J Thomson Avenue, Cambridge CB3 0US, 
United Kingdom}

\author{Emilio Artacho}
\affiliation{Theory of Condensed Matter, Cavendish Laboratory, 
University of Cambridge, J J Thomson Avenue, Cambridge CB3 0US, 
United Kingdom}
\affiliation{CIC Nanogune and DIPC, Tolosa Hiribidea 76, 
San Sebasti\'an, Spain}
\affiliation{Ikerbasque, Basque Foundation for Science, 48011 Bilbao, Spain}

\date{\today}

\begin{abstract}
  Fluctuations in the energy lost by nuclei projectiles to electrons 
in matter provide insight into this paradigmatic quantum dissipation process.
  Here we introduce a first-principles method for propagating large 
ensembles of energetic ions through crystal channels over extended 
path lengths, using non-equilibrium force fields constructed from 
real-time time-dependent density-functional theory calculations. 
  Applied to helium ions that traverse silicon single-crystal
along (100) thin films, the method reveals trajectory-induced
straggling that increases with velocity, consistent with 
experimental measurements, and persists under narrow 
exit-angle selection. 
  We show that the energy-loss variance grows non-linearly with material 
thickness between 200 and 450 nm, with covariance between 
earlier and later losses dominating this growth.
  Our calculations ratify expectations of an intrinsic straggling
(of quantum origin) for hyperchanneling conditions, where the
trajectory-induced contribution we obtain is a small fraction of 
what measured, consistent with a model-based estimate of intrinsic 
energy-loss straggling along a fixed projectile trajectory. 
  Our work clarifies the role of projectile dynamics in 
transmitted-energy broadening and establishes an ab initio 
route to quantifying this contribution.
\end{abstract}

\maketitle

  Ion-matter interactions underpin applications ranging from 
fusion materials to particle-beam therapy \cite{ZINKLE200912, 
levin2005proton, bagatin2018ionizing}. 
  Mono-energetic ions entering a target can lose different 
amounts of energy to its electrons. 
  At depth $z$, the electronic energy-loss straggling is defined 
as the variance of the cumulative electronic energy loss 
$\Delta E_e(z)$, $\Omega_e(z)=\langle \Delta E_e(z)^2\rangle-
\langle \Delta E_e(z)\rangle^2$, where the brackets denote a
quantum ensemble average~\cite{sigmund2006particle}. 
  The trajectory-induced contribution arises from differences 
in mean loss among ion trajectories, while there is an intrinsic 
contribution that arises from quantum fluctuations in energy 
transfer along a fixed trajectory ~\cite{melvin1975energy,selau2021energy}. 
  Bohr's early theory predicts a variance proportional 
to path length for fast ions undergoing independent collisions 
in a uniform electron gas~\cite{bohr1948penetration}. 
  Later theories extended straggling calculations to lower 
velocities~\cite{LindhardScharff1953,bonderup1971stopping,
chu1976calculation}, and quantum collision models resolved 
fluctuations at fixed impact parameter~\cite{grande1991impact,
grande2004ionization,selau2021energy}. 
  In crystals, atomic rows steer channeled ions away from 
close collisions, yet trajectories within the same channel 
can sample different electron densities~\cite{gemmell1974channeling}\cite{jarvis1979channeling}. 
  Lohmann \textit{et al.}\ found that electronic straggling 
increased with velocity for helium ions transmitted along 
Si $[100]$ within $0.2^\circ$ of the incident direction \cite{lohmann2023trajectory}. 
  Ions emerging at narrow exit angles can sample different 
electronic environments. 
  Connecting their measured energy spread to the underlying 
ion dynamics requires quantifying how trajectory-induced 
straggling accumulates with depth and how much of it survives 
exit-angle selection.
  Separating trajectory-induced and intrinsic straggling is 
difficult as both contributions broaden the transmitted energy 
distribution. 
  The Penn-TCS model estimates straggling from a weighted 
ensemble of homogeneous electron gases, leaving individual 
channeling paths unresolved~\cite{selau2020stopping, vos2018influence}. 

\begin{figure}[t]
  \centering
  \includegraphics[
    width=\columnwidth
  ]{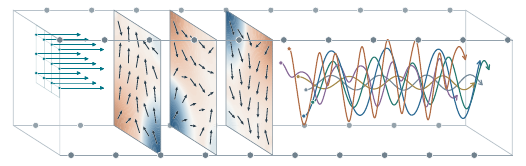}
   \caption{First-principles workflow for trajectory-induced electronic straggling.
   \textit{Left:} rt-TDDFT calculations sample forces on He ions moving at fixed 
   velocities along selected straight paths through the Si [100] channel. 
   \textit{Center:} Fourier fits to symmetry-expanded data, with local
   corrections near atomic rows, yield velocity-dependent three-dimensional
   force fields, shown in transverse slices. \textit{Right:} The fields determine the deflection and energy-loss of ions launched uniformly across the channel. Colored curves trace ion trajectories and gray spheres denote Si atoms.}
  \label{fig:ENO1}
\end{figure}

\begin{figure*}[!t]
  \centering
  \includegraphics[width=0.85\textwidth]{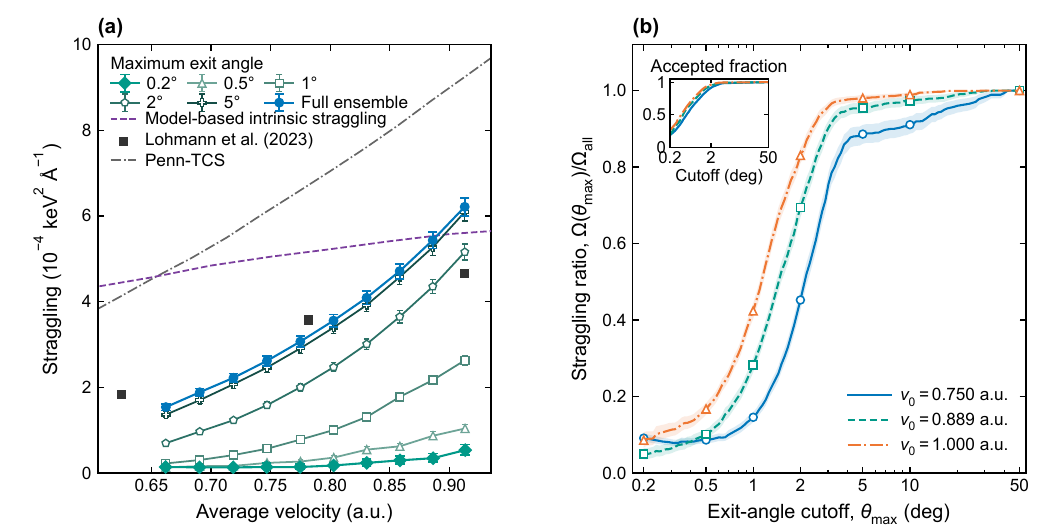}
  \caption{Velocity and exit-angle dependence of energy-loss straggling for
    He ions incident along Si $[100]$. (a) Trajectory-induced straggling at
    $L=200$~nm for the full transmitted ensemble (blue circles) and exit-angle
    cutoffs of $0.2^\circ$ (green diamonds), $0.5^\circ$, $1^\circ$,
    $2^\circ$, and $5^\circ$. The average velocity is
    $\bar v=(v_0+v_{\mathrm F})/2$, with $v_{\mathrm F}$ taken at the peak
    of each ensemble's exit-energy distribution. Black squares show measurements by
    Lohmann \textit{et al.}~\cite{lohmann2023trajectory}. The purple dashed
    and gray dash-dotted curves give the channel-center estimate of intrinsic
    straggling and the bulk Penn--TCS reference, respectively.
    (b) Conditional straggling
    $\Omega(\theta_{\max})=\operatorname{Var}[\Delta E\mid
    \theta_{\mathrm{exit}}\leq\theta_{\max}]/L$, normalized to the unrestricted
    value $\Omega_{\mathrm{all}}$ at each incident velocity $v_0$. Here
    $\Delta E$ is the projectile energy loss. The inset
    shows the fraction of transmitted ions within each cutoff.}
  \label{fig:ENO2}
\end{figure*}

  Real-time time-dependent density-functional theory (rt-TDDFT) 
has been extensively used to follow the electronic response to a 
moving ion and calculate electronic stopping power
\cite{pruneda2007electronic,correa2012nonadiabatic,zhou2026dual, yost2017examining}.
  However, direct propagation of large ensembles over hundreds of nanometers
remains computationally prohibitive. 
  Langevin models informed by first-principles calculations describe
electron-ion energy exchange in collision cascades~\cite{Tamm2018,Tamm2019}.
  Ion-range simulations have coupled projectile motion
to rt-TDDFT through scalar stopping powers~\cite{sand2019heavy} or
tensorial electronic friction~\cite{kiely2026trajectory}. Other studies
have related path-dependent stopping in Si to the local electron
density~\cite{nunez2025path} and predicted the spread in Bragg-peak
depths from longitudinal stopping forces~\cite{ward2024accelerating}.
  Binary-collision simulations with experimentally calibrated stopping
have also reproduced features of angle-resolved He transmission spectra
in Si~\cite{holevnak2024assessing}. 
  Predicting trajectory-induced straggling requires tracking how 
ions move through the crystal and how differences in their electronic 
energy-loss accumulate with material depth. 

 Here we address the problem directly from first
principles without relying on intermediate models.
  For the purpose we obtain the non-equilibrium velocity 
dependent force on the projectile as the Ehrenfest 
force $\mathbf{F}$ given by rt-TDDFT.
  We use straight constant-velocity $v$ trajectories to 
obtain $\mathbf{F}(\mathbf{r},v)$ at any point within a 
supercell.
  In addition to the approximations implied in rt-TDDFT
and the customary assumption of pure electronic stopping 
(Si atoms do not move), the main assumption used here
is the neglect of the difference in the dynamics 
history between the straight trajectories and the real
ones.
  We concentrate here on channeling conditions, where
such differences are minimised.
  Using the obtained $\mathbf{F}(\mathbf{r},v)$
we propagate large ensembles of He ions through a 
single-crystal (100) thin film of silicon, 
resolving transverse motion and slowing. 
  At fixed thickness, we quantify how incident velocity 
and exit-angle selection affect the
variance of energy-loss among projectile trajectories. 
  Following the same ensemble to successive depths, 
we determine how much of the variance growth 
arises from correlations between earlier and later losses.

\begin{figure}[!t]
  \centering
  \includegraphics[
    width=\columnwidth,
    keepaspectratio
  ]{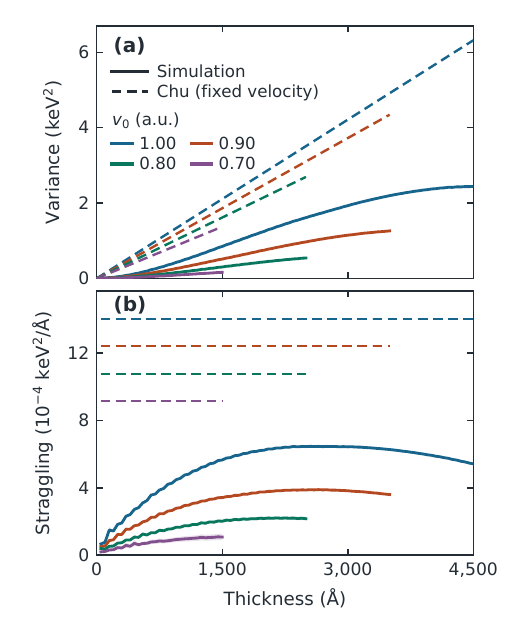}

\caption{Thickness dependence of energy-loss fluctuations for He ions
incident along Si $[100]$. (a) Variance $V(L)=\operatorname{Var}[\Delta E(L)]$
of the cumulative projectile energy loss $\Delta E$
at different material thicknesses $L$. (b) Trajectory-induced straggling.
Solid curves include the full trajectory ensemble at each depth
without angular selection. The available samples contain 8,000 trajectories
at incident velocities $v_0=1.00$, $0.90$, $0.80$, and $0.70$~a.u.,
respectively. Dashed lines give the bulk reference of straggling using the Chu model evaluated at each fixed incident velocity.}
\label{fig:thickness_variance_straggling}

\end{figure}

  We calculated the forces on He projectiles using rt-TDDFT in Qb@ll 
with the  Perdew--Burke--Ernzerhof functional \cite{perdew1996generalized}. 
  The periodic Si supercell consists of 
$3\times3\times3$ conventional diamond cells with 216 fixed atoms and lattice 
parameter $a=5.48$~\AA. We used SG15 optimized
norm-conserving Vanderbilt pseudopotentials (v1.2) \cite{schlipf2015optimization} and a 70~Ry plane-wave
cutoff, treating the Si $3s^2 3p^2$ electrons explicitly. 
The He pseudopotential had valence charge two, and we introduced 
the projectile without adding electrons to the host. 
We propagated the Kohn--Sham orbitals using enforced time-reversal symmetry with a 1~as timestep. 
We prescribed 48 straight paths parallel to $[100]$, 
with entrance positions evenly distributed across one quarter of the channel cross section. 
At each projectile velocity (0.50, 0.75, and 1.00~a.u.), 
we retained force data from the final complete 
spatial period of each path to avoid transient effects.

  We used the 32 crystal symmetries to extend the rt-TDDFT force data from the sampled quarter of the 
channel cross section to symmetry-equivalent positions throughout the conventional Si unit cell. 
  For each operation $(R,\mathbf{t})$, a force $\mathbf{F}$ at $\mathbf{r}$ determines the force $R\mathbf{F}$
at $R\mathbf{r}+\mathbf{t}$. 
  At each incident velocity, we fitted a periodic three-dimensional Fourier expansion 
to the symmetrically extended force data across the Si unit cell.
  We then superposed localized corrections on this field to resolve sharper spatial variations near the Si atomic rows. 
  We fitted the coefficients by regularized least squares, assigning equal total weight to each of the 42 classes of symmetry-equivalent paths.
  We interpolated the reconstructed fields linearly in projectile velocity and added a separate conservative short-range semicore correction.

  We launched large ensembles of He ions parallel to Si $[100]$, using
stratified random sampling to distribute their entrance positions
uniformly across the channel cross section. 
  We integrated the equations of motion in the reconstructed force field using the velocity-Verlet algorithm.
  At each sampled depth $L$, we recorded the kinetic energy and exit angle $\theta_{\mathrm{exit}}$ of each ion crossing a plane normal to the beam. 
  We defined $\theta_{\mathrm{exit}}$ as the angle between the ion velocity at the crossing and the incident beam direction. 
  To match the experimental angular acceptance~\cite{lohmann2023trajectory}, we selected trajectories with $\theta_{\mathrm{exit}}\leq 0.2^\circ$. We applied this selection after propagation, independently at each depth, and compared the energy-loss distribution of the selected ions with that of all trajectories reaching the same plane.

For He ions traversing $L=200$~nm of Si along $[100]$, trajectory-dependent
straggling increases with average projectile velocity in the full transmitted
ensemble. This trend persists at every exit-angle cutoff shown in
Fig.~2(a), down to $0.2^\circ$. Following Lohmann
\textit{et al.}~\cite{lohmann2023trajectory}, we plot each ensemble at
$\bar v=(v_0+v_{\mathrm F})/2$, where $v_0$ is the incident velocity and
$v_{\mathrm F}$ is the velocity corresponding to the peak of the ensemble's
exit-energy distribution.

For an exit cone of half-angle $\theta_{\max}$, the trajectory-dependent
straggling coefficient is
\begin{equation}
\Omega(\theta_{\max}) =
\frac{1}{L}\operatorname{Var}\!\left[
\Delta E \,\middle|\, \theta_{\mathrm{out}}\leq\theta_{\max}
\right].
\label{eq:angular_straggling}
\end{equation}
where $\Delta E$ is the energy lost by the projectile.
The $0.2^\circ$ cone accepts 19--26\% of the transmitted ions, yet
$\Omega(0.2^\circ)$ is only 4.6--9.1\% of the unrestricted value
$\Omega_{\mathrm{all}}$ at the same incident velocity.
This narrowing shows that an ion's exit angle carries information
about its accumulated loss. The sharp rise in
$\Omega(\theta_{\max})/\Omega_{\mathrm{all}}$ between $1^\circ$ and $5^\circ$
shows that including ions emerging only a few degrees off axis recovers
much of the full-beam variance.

Under approximately matched angular acceptance, our model quantifies the contribution of trajectory-induced straggling to the total electronic energy-loss straggling measurements, providing a microscopic benchmark for assessing additional broadening mechanisms. Within the \(0.2^\circ\) exit-angle acceptance used to approximate the experimental selection, the calculated trajectory-induced contribution of straggling follows the qualitative increase with velocity and remains substantially below experimental measurements over the common velocity range. Relative to the unrestricted full ensemble, the narrow acceptance strongly suppresses the variance associated with different trajectory histories. The remaining discrepancy is consistent with important contribution from intrinsic straggling, which can occur for identical projectile trajectories. Thermal disorder, charge-state fluctuations and beam broadening can also contribute to the experimental measurement.

To estimate the scale of these intrinsic fluctuations, 
we consider a bare He ion moving at constant velocity $v$ along the center of the Si
$[100]$ channel. Using the atomic coupled-channel method of Grande and
Schiwietz~\cite{grande1991impact}\cite{grande2004ionization}, we calculate the variance
$\sigma_b^2(v)$ of the total energy transferred to the four Si
valence electrons at impact parameter $b$. The initial Si atom is
represented by an equal mixture of three $3s^2 3p^2$ states. Assuming independent encounters, the
variance per unit length is $C(v)=a^{-1}\sum_b n_b\sigma_b^2(v)$,
where $n_b$ counts Si atoms at each of seven impact parameters within
one axial period. Our estimate of intrinsic straggling is comparable in magnitude
to the jellium-based Penn--TCS prediction and increases gradually with projectile
velocity.

  To trace how the trajectory-induced straggling develops during propagation, 
we record the cumulative loss \(\Delta E(z)\) at \(5\)~nm intervals. 
  For incident velocities \(v_0=0.70\), \(0.80\), \(0.90\), and \(1.00\)~a.u., 
the maximum thicknesses are \(150\), \(250\), \(350\), and \(450\)~nm, respectively. 
  Figure~3(a) shows the cumulative variance \(V(z)=\operatorname{Var}[\Delta E(z)]\), and Fig.~3(b) shows the 
corresponding trajectory-induced straggling. 

At a given thickness, higher incident velocities yield a larger
trajectory-inducedloss variance $V(z)$. We evaluate electronic energy-loss straggling 
calculated from the Chu model for
He in Si at each incident velocity ~\cite{chu1976calculation,lohmann2023trajectory}.
Each layer of thickness $\Delta z$ then adds the same variance, giving linear growth with depth.
For channeled ions, the variance evolves during propagation, and trajectory-induced straggling rises to a
broad maximum and then falls even as $V(z)$ continues to grow.
At $v_0=1$~a.u., this crossover occurs near 250~nm.

As the ions slow and sample different regions of the channel, the
variance of the loss in a layer of fixed thickness can change with
depth, producing nonlinear growth for independent increments.
To examine this thickness dependence, we follow a fixed ensemble of ions
from launch at $v_0=1.00$~a.u. to a depth of 450~nm. For the
additional loss $\delta E=\Delta E(z+\Delta z)-\Delta E(z)$, the change
in cumulative variance is
\begin{equation}
\begin{aligned}
V(z+\Delta z)-V(z)
&= \operatorname{Var}[\delta E] + 2\,\operatorname{Cov}[\Delta E(z),\delta E].
\end{aligned}
\label{eq:variance_increment}
\end{equation}
Taking 200-450~nm as a single interval, the covariance term accounts
for 79.7\% of the variance gained over that interval. Ions that lose
more energy than average in the first 200~nm thus tend to lose more
than average in the subsequent 250~nm.

At fixed incident energy, an ion's velocity reflects its accumulated
energy loss, while its transverse motion influences subsequent
encounters with Si atomic rows. The evolving projectile state
can carry correlations between losses in successive intervals.
Adding the loss variances of the two intervals independently would
give $1.48~\mathrm{keV}^2$ at 450~nm, compared with the observed
fixed-ensemble variance of $2.44~\mathrm{keV}^2$.

In conclusion, we have developed a trajectory-resolved framework for 
following large ensembles of ions as they deflect and slow in crystal channels, using non-equilibrium forces obtained directly from first-principles calculations. For He channeled along Si $[100]$, we find that trajectory-induced straggling increases with projectile velocity, consistent with the experimental trend. This trend persists under the narrow experimental exit-angle acceptance, which strongly suppresses the trajectory-induced contribution. Using the coupled-channel method, we find that intrinsic fluctuations along a fixed trajectory could account for part of the difference between the experimental measurements and the calculated trajectory-inducedcontribution. Following the same ions through the crystal reveals that the cumulative energy-loss variance grows nonlinearly with thickness. 

\begin{acknowledgments}
  We are grateful for discussions with Runfeng Zhou and Noor Ul Ain.
  We acknowledge United Kingdom's EPSRC funding through
Grant no. EP/V062654/1.
  EA acknowledges funding from the Spanish 
MCIN/AEI/10.13039/501100011033 through grants 
PID2022-139776NB-C65 and PID2025-174822NB-C32, 
as well as a Mar\'{\i}a de Maeztu award to Nanogune, 
Grant CEX2020-001038-M, and from the European Commission
Horizon MSCA-SE Project MAMBA (Grant No. 101131245).
  We also acknowledge computational time provided by the Spanish HPC Network, RES, in the Mare
Nostrum V computer at the Barcelona Supercomputing
Centre, through grants FI-2025-3-0062 \& FI-2026-1-0071.

\end{acknowledgments}


\bibliography{straggling}

\end{document}